\documentclass[11pt,a4paper]{article}
\usepackage[a4paper,margin=25mm]{geometry}
\usepackage{lmodern}
\usepackage{xcolor}
\usepackage{caption}
\usepackage{titlesec}
\titleformat{\section}{\Large\sffamily\bfseries}{\thesection}{0.7em}{}
\titleformat{\subsection}{\large\sffamily\bfseries}{\thesubsection}{0.7em}{}
\titleformat{\subsubsection}{\normalsize\sffamily\bfseries}{\thesubsubsection}{0.7em}{}
\usepackage{microtype}
\usepackage{adjustbox}
\usepackage{placeins}
\usepackage[utf8]{inputenc}
\usepackage[T1]{fontenc}
\usepackage{cite}
\usepackage{amsmath,amssymb,amsfonts}
\usepackage{graphicx}
\usepackage{textcomp}
\usepackage{booktabs,array}
\usepackage{ifmtarg}
\usepackage{pgfplotstable}
\pgfplotsset{compat=1.18}
\providecommand{\xfigwd}{\columnwidth}

\definecolor{ForestGreen}{cmyk}{0.91,0,0.88,0.12}
\usepackage[hidelinks]{hyperref}
\definecolor{ansdraft}{rgb}{0.65,0,0}

\newcommand{\ket}[1]{\lvert #1\rangle}
\newcommand{\bra}[1]{\langle #1\rvert}

\providecommand{\xfigwd}{\columnwidth}
\def\BibTeX{{\rm B\kern-.05em{\sc i\kern-.025em b}\kern-.08em
 T\kern-.1667em\lower.7ex\hbox{E}\kern-.125emX}}
\begin{document}
\title{\sffamily\bfseries Scalable Quantum Feature Mapping for Predictive Analytics and Risk Intelligence in Healthcare}
\author{\large Arthur Guilherme da Frota Brito Machado$^{1,2}$, Rafael S. do Carmo$^{3}$,\\
\large Eduardo Balbino de Andrade$^{4}$, Marlon Melo Moura$^{1}$,\\
\large Luis Francisco S. L. Gomes$^{5}$, and Victor Hugo C. de Albuquerque$^{1}$\\[1em]
\small $^{1}$Graduate Program in Teleinformatics Engineering (PPGETI), Federal University of Cear\'a (UFC),\\
\small Fortaleza, CE, Brazil\\
\small $^{2}$AFPAR Multi Capital LTDA, Fortaleza, CE, Brazil\\
\small $^{3}$School of Sciences, S\~ao Paulo State University (UNESP), Bauru, SP, Brazil\\
\small $^{4}$Department of Electrical Engineering, Federal University of Cear\'a (UFC), Fortaleza, CE, Brazil\\
\small $^{5}$Department of Computing, Federal University of Cear\'a (UFC), Fortaleza, CE, Brazil\\[0.6em]
\small Corresponding author: Victor Hugo C. de Albuquerque (\texttt{victor.albuquerque@ufc.br})}
\date{}
\maketitle
\begin{abstract}
We investigate a Heisenberg projected quantum feature map (PQFM) for healthcare predictive analytics using two Brazilian datasets: chemotherapy authorizations (SIA-SUS) and health insurance claim denials (ANS). To enable scalable feature extraction, we extend the previously developed Python library \textit{pqfmlib} by incorporating a TileLang backend alongside the existing Qiskit and CUDA-Q implementations. On a Colab A100, TileLang extracted features for ten fixed inputs in 3.4~ms on SIA-SUS and 4.3--4.4~ms on ANS. On the same local circuits, it was $14.6$--$16.7\times$ faster than Qiskit Aer and $35.8$--$39.1\times$ faster than CUDA-Q. We compare quantum and principal component analysis (PCA)-based feature engineering, employing SHAP-based feature selection to maintain a fixed number of predictors. Five classifiers are evaluated over ten consecutive test semesters. On SIA-SUS, the PCA-based approach outperforms the Heisenberg PQFM across four of the five classifiers, despite modest improvements of the latter over conventional classical models in some cases. On ANS, neither feature engineering approach surpasses the conventional classical baseline for four of the five classifiers. These findings highlight the importance of classical feature engineering controls for reliably assessing the predictive benefits of quantum feature maps in healthcare applications.

\end{abstract}
\noindent\textbf{Keywords:} 
Healthcare analytics, hybrid quantum--classical learning, projected quantum feature maps, temporal validation, TileLang.
\par\medskip
\section{Introduction}
\label{sec:intro}
Healthcare systems generate large volumes of administrative data that can support predictive analytics at different levels of decision-making, from healthcare resource allocation to financial risk assessment~\cite{ahmed2023harnessing,basile2026exploitation}. Anticipating fluctuations in healthcare demand may assist establishments in planning their operational capacity~\cite{sharafat2021patientflownet,ribeiro2026artificial}, while identifying health insurers at risk of elevated claim denial rates may support financial monitoring and regulatory decision-making~\cite{jadoon2026machine}. These applications involve heterogeneous tabular data and evolving temporal patterns, requiring predictive models capable of generalizing to future observations~\cite{ji2023large}. In this context, investigating alternative feature representations constitutes a promising research direction for improving the predictive performance of classical machine learning models~\cite{bengio2013representation}.

Quantum machine learning (QML) has emerged as an alternative approach to exploring new representations of classical data through quantum systems~\cite{schuld2019quantum,barreto2024why}. Among the approaches proposed in the literature, projected quantum feature maps (PQFMs) employ data-dependent quantum states to generate classical features from the expectation values of selected observables~\cite{huang,pqfm}. These features can subsequently be used by conventional machine learning algorithms, either independently or in combination with the original classical predictors. Recent studies have investigated Hamiltonian-based quantum feature extraction in applications involving molecular toxicity, biomedical classification, and financial risk assessment~\cite{simen2025quenched,simen2025digitized,ferenczi2025credit}. Despite the growing interest in QML for healthcare applications~\cite{ullah2024quantum}, its predictive benefits on large administrative healthcare datasets, particularly under temporal evaluation protocols and against classical feature engineering alternatives, remain insufficiently established.

In this work, we investigate the Heisenberg PQFM~\cite{huang,ciceri2025enhanced,ferenczi2025credit}, implemented in the Python library \textit{pqfmlib}~\cite{pqfm,carmo_pqfmlib_2026}, on two publicly available Brazilian healthcare datasets. The first, obtained from the Outpatient Information System of the Brazilian Unified Health System (SIA-SUS)\cite{datasus}, concerns the prediction of unusually high demand for chemotherapy authorizations at healthcare establishments in the following month. The second, obtained from the Claim Denial Indicators Panel of the Brazilian National Regulatory Agency for Private Health Insurance and Plans (ANS)~\cite{ans}, concerns the prediction of elevated claim denial rates among health insurers in the following semester. Together, these datasets comprise more than 46,000 observations and allow us to investigate quantum feature engineering in two distinct healthcare applications involving different prediction horizons and operational objectives.

The volume of healthcare data and the repeated feature extraction required by temporal evaluation pose computational challenges for conventional quantum circuit simulation. To address these challenges, we extend \textit{pqfmlib} by incorporating TileLang~\cite{tilelang}, a high-performance GPU programming framework, alongside the existing Qiskit and CUDA-Q backends. By exploiting circuit locality, algebraic identities of Heisenberg interactions, and GPU parallelization, our implementation substantially reduces the computational cost of quantum feature extraction without introducing approximations to the feature map. However, computational scalability alone does not establish the predictive benefits of quantum-generated features, which require careful benchmarking against classical alternatives~\cite{bowles2024}. Accordingly, we compare the Heisenberg PQFM with both conventional classical models and a simple classical feature engineering strategy based on principal component analysis (PCA). Both feature engineering approaches augment the original representation with transformed features and employ SHAP-based feature selection~\cite{shap} to preserve the original number of predictors. Five classifiers are evaluated over ten consecutive test semesters using an expanding-window protocol to assess their generalization to future healthcare observations~\cite{ji2023large,machado2026governed}.

Our results indicate that the investigated Heisenberg PQFM does not provide consistent predictive gains over classical alternatives. For SIA-SUS, the PCA-based feature engineering approach outperforms the quantum-enhanced models in four of the five classifiers in terms of mean average precision, whereas for ANS, conventional classical models achieve superior mean average precision for four of the five classifiers. These findings highlight the importance of incorporating classical feature engineering strategies into QML benchmarks to avoid incorrectly attributing predictive improvements to quantum feature extraction.

The main contributions of this work are as follows:

\begin{itemize}
    \item A large-scale temporal evaluation of Heisenberg PQFMs across 46,428 distinct observations from two real-world healthcare applications involving demand forecasting and financial risk assessment.

    \item An extension of \textit{pqfmlib} with a TileLang backend that combines algorithmic optimizations and GPU parallelization for scalable and exact quantum feature extraction.

    \item A comparative evaluation of classical and quantum feature engineering strategies under a fixed number of predictors and consistent temporal validation conditions.

    \item Empirical evidence that the predictive gains obtained through quantum feature engineering can be surpassed by simple classical feature transformations, emphasizing the need for rigorous benchmarking in applied QML.
\end{itemize}
\section{Methodology}
\label{sec:methodology}

\begin{figure}[!t]
    \centering
    \includegraphics[width=0.650\textwidth]{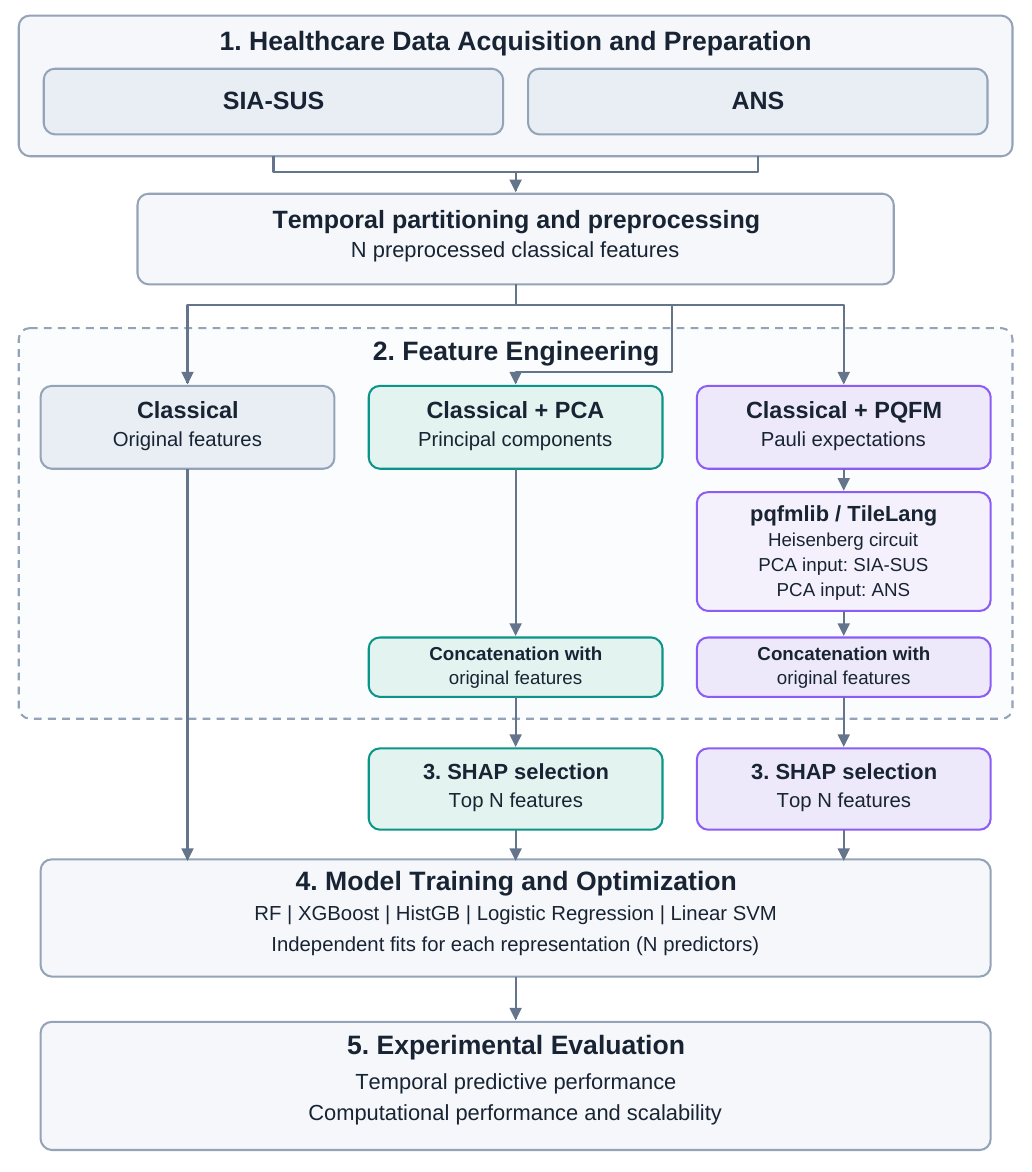}
    \caption{Proposed methodological workflow for healthcare predictive analytics using classical and quantum feature engineering.}
    \label{fig:methodology}
\end{figure}

The methodological workflow adopted in this study, illustrated in Fig.~\ref{fig:methodology}, comprises five interconnected stages: healthcare data acquisition and preparation, classical and quantum feature engineering, feature selection, model training, and experimental evaluation. Three predictive approaches are investigated: conventional classical machine learning, classical machine learning enhanced with PCA-based features, and hybrid quantum--classical machine learning using the Heisenberg PQFM. Quantum feature extraction is performed using the extended \textit{pqfmlib} library, incorporating the proposed TileLang backend. All three approaches are evaluated under a common temporal validation protocol, enabling a comparative analysis of predictive performance, while the computational efficiency of quantum feature extraction is assessed separately.

\subsection{Healthcare Datasets and Prediction Tasks}
\label{sec:tasks}
%
This study considers two publicly available Brazilian healthcare datasets representing distinct aspects of healthcare management: outpatient service demand and health insurance claim denials. The first dataset was constructed from chemotherapy authorization records available through the Outpatient Information System of the Brazilian Unified Health System (SIA-SUS)~\cite{datasus}, whereas the second was obtained from the Claim Denial Indicators Panel published by the Brazilian National Regulatory Agency for Private Health Insurance and Plans (ANS)~\cite{ans,ansdata}. Both datasets were organized as longitudinal panels, with observations corresponding to establishment--months and insurer--semesters, respectively. A semester runs from January through June or from July through December. In both cases the outcome in the next period determines the class label.

\subsubsection{Monthly Chemotherapy Authorizations}
\label{subsec:siasus}

The SIA-SUS dataset was constructed from chemotherapy records (AQ) covering the period from January 2015 to December 2025. The data preparation pipeline considers 3,547 Parquet files organized by Brazilian state and processing month. To reduce memory consumption, each file is processed independently, with repeated authorization records consolidated before aggregating the data by healthcare establishment and month. The resulting longitudinal panel comprised 39,286 observations from 356 establishments. Missing months between the first and last recorded activity of each establishment were assigned zero recorded production, yielding 39,816 observations.

For each establishment $e$, identified by its National Registry of Healthcare Establishments (CNES) code, let $d_{e,t}$ be the number of high-complexity outpatient procedure authorizations (APACs) for chemotherapy in processing month $t$. We calculate the 90th percentile $\ell_{e,t}$ of the twelve counts $d_{e,t-11},\ldots,d_{e,t}$ by linear interpolation. The label for month $t+1$ is given by

\begin{equation}
    y_{e,t+1}=\mathbf{1}\{d_{e,t+1}>\ell_{e,t}\},
    \label{eq:sia_target}
\end{equation}

\noindent where $\mathbf{1}$ is the indicator function.

Suppose, for example, that the 90th percentile of the counts from February of the previous year through January is 40. We label the following February positive if the establishment records 41 or more authorizations and negative if it records 40 or fewer. We also supply $\ell_{e,t}$ to the classifier as a predictor. This definition identifies unusually high volumes of processed chemotherapy authorizations relative to historical activity, rather than actual healthcare capacity constraints, which cannot be directly assessed from the available data.

After excluding observations without sufficient historical information or a valid subsequent outcome, the final dataset comprised 35,300 observations from 341 establishments, with target months from February 2016 to December 2025. In 13,048 cases (36.96\%), the next count exceeded the historical percentile. The percentile refers to twelve past counts at one establishment, whereas the percentage refers to subsequent counts across all establishments and months.

We use 24 predictors, comprising 23 numerical variables and one categorical variable. These include $d_{e,t}$ and the counts one, two, three, six and twelve months earlier, as well as the mean and standard deviation over windows of three, six and twelve months. The other predictors describe patient volume and expenditure on a logarithmic scale, mean expenditure per APAC, authorization type and geographic origin, $\ell_{e,t}$, state, trend and seasonality. 

\subsubsection{Claim Denials in the Following Semester}
\label{subsec:ans}

The ANS dataset was constructed from the Claim Denial Indicators Panel, which provides information on healthcare claim denials, payment times, outstanding claims, and health insurer characteristics. Using five data files from the July 20, 2026 release~\cite{ansdata}, we organized the records into a longitudinal panel in which each observation corresponds to a health insurer in a given calendar semester. Each observation in semester $s$ was matched to its corresponding outcome in semester $s+1$.

Let $g^{\mathrm{final}}_{o,s}$ denote the final claim denial rate (\emph{glosa}) that ANS reports for insurer $o$ in semester $s$~\cite{ans,ansdata}. Unlike the establishment-specific historical threshold adopted for SIA-SUS, we use a fixed threshold of 10\% for all insurers. The binary classification target for semester $s+1$ is defined as

\begin{equation}
    y_{o,s+1}=\mathbf{1}\{g^{\mathrm{final}}_{o,s+1}\geq 10\%\},
    \label{eq:ans_target}
\end{equation}

\noindent where $\mathbf{1}$ is the indicator function. Thus, a positive outcome indicates that the insurer reaches or maintains a final claim denial rate of at least 10\% in the following semester, regardless of its current rate.

The resulting dataset comprised 11,128 insurer--semester observations from 1,013 insurers, with target semesters ranging from the second half of 2019 to the second half of 2025. Of these observations, 1,003 (9.01\%) correspond to positive outcomes.

We use 17 predictors, including the initial and final claim denial rates in semester $s$, their difference, mean payment time, and the proportions of outstanding claims by number and monetary value. The other predictors describe insurer characteristics and historical claim denial rates.

Historical predictors include the final claim denial rates in semesters $s-1$ and $s-2$, as well as the difference between the rates in semesters $s$ and $s-1$. These lagged predictors refer to actual calendar semesters rather than consecutive available records. When the rate for a given historical semester is unavailable, the corresponding predictor is treated as missing. Missing numerical predictors are imputed using their respective training-set medians, as described in Section~\ref{subsec:preprocessing}.

\subsubsection{Data Preprocessing}
\label{subsec:preprocessing}

Both datasets undergo a preprocessing pipeline consisting of missing value imputation, categorical encoding, and feature standardization. Missing numerical values are imputed using the median of each predictor estimated from the training set. Categorical variables are imputed and subsequently transformed using one-hot encoding.

Numerical variables are standardized according to

\begin{equation}
    \tilde{x}_j = \frac{x_j-\mu_j}{\sigma_j},
    \label{eq:standardization}
\end{equation}

\noindent where $\mu_j$ and $\sigma_j$ denote the mean and standard deviation of the $j$-th predictor estimated from the training set, respectively. For SIA-SUS, the one-hot encoded variables retain their binary representation, whereas for ANS these variables are also standardized.

After preprocessing, the original 24 predictors of SIA-SUS are expanded to 50 features, while the 17 predictors of ANS are expanded to 28 features. These representations constitute the common starting point for the three predictive approaches investigated in this study: conventional classical machine learning, PCA-based feature engineering, and quantum feature engineering.

To prevent data leakage~\cite{leakage}, all preprocessing transformations are fitted exclusively on the training data and subsequently applied to the validation and test sets. After model selection, when the training and validation sets are combined for the final model fitting, all preprocessing parameters are re-estimated using the combined dataset. Table~\ref{tab:datasets} summarizes the main characteristics of both datasets.

\begin{table}[!t]
    \caption{Summary of the healthcare datasets investigated in this study.}
    \label{tab:datasets}
    \centering
    \small
    \begin{adjustbox}{max width=\linewidth}
    \begin{tabular}{lcc}
        \hline
        \textbf{Characteristic} & \textbf{SIA-SUS} & \textbf{ANS} \\
        \hline
        Observations & 35,300 & 11,128 \\
        Establishments / insurers & 341 & 1,013 \\
        Original predictors & 24 & 17 \\
        Preprocessed features & 50 & 28 \\
        Positive outcomes & 13,048 & 1,003 \\
        Positive class prevalence & 36.96\% & 9.01\% \\
        Prediction horizon & One month & One semester \\
        Outcome threshold & Rolling P90 & Fixed 10\% \\
        \hline
    \end{tabular}
    \end{adjustbox}
\end{table}

\subsection{Projected Quantum Feature Maps}
\label{sec:maps}

Quantum feature maps encode classical data into quantum states, providing an alternative representation in a quantum Hilbert space~\cite{schuld2019quantum,huang}. Rather than directly accessing this high-dimensional representation, projected quantum feature maps (PQFMs) extract a finite set of classical features from the expectation values of selected quantum observables~\cite{huang,pqfm}. This approach enables the resulting features to be processed by conventional machine learning algorithms.

Let $z\in\mathbb{R}^{d}$ denote a classical input vector, $\ket{\psi_0}$ a fixed initial quantum state, and $U(z)$ a data-dependent unitary operator. The encoded quantum state is given by

\begin{equation}
    \ket{\psi(z)}=U(z)\ket{\psi_0}.
    \label{eq:quantum_encoding}
\end{equation}

Given a set of Hermitian observables $\{O_k\}_{k=1}^{m}$, the projected quantum feature map is defined as

\begin{equation}
    \phi_k(z)=\bra{\psi(z)}O_k\ket{\psi(z)},
    \quad k=1,\ldots,m.
    \label{eq:pqfm}
\end{equation}

The resulting feature vector is

\begin{equation}
    \phi(z)=[\phi_1(z),\ldots,\phi_m(z)]\in\mathbb{R}^{m}.
    \label{eq:quantum_features}
\end{equation}

The properties of this representation depend on the initial quantum state, the data encoding strategy, the structure of the quantum evolution, and the choice of observables. Different Hamiltonians and interaction topologies can therefore lead to distinct feature representations~\cite{simen2025quenched,simen2025digitized,pqfm}.

\begin{figure}[!t]
    \centering
    \includegraphics[width=\textwidth]{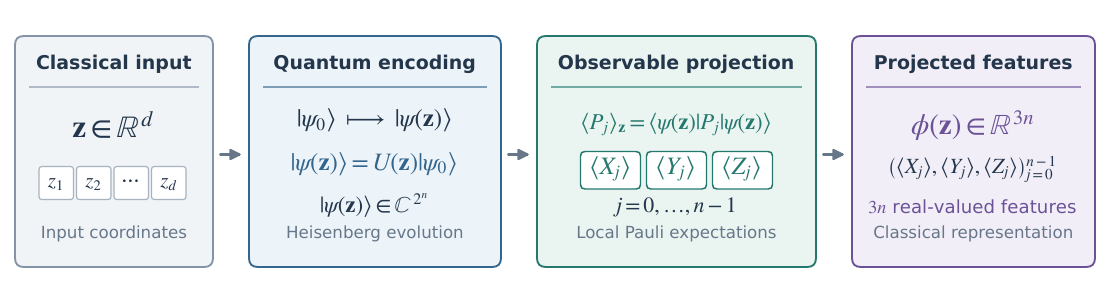}
    \caption{Schematic representation of the Heisenberg projected quantum feature map, transforming classical inputs into $3n$ real-valued features through local Pauli expectation values.}
    \label{fig:pqfm_projection}
\end{figure}

\subsubsection{Heisenberg Feature Map}
\label{subsec:heisenberg}

In this work, we employ the Heisenberg PQFM~\cite{huang,ciceri2025enhanced,ferenczi2025credit}, as implemented in \textit{pqfmlib}~\cite{pqfm,carmo_pqfmlib_2026}. This feature map considers a one-dimensional chain of $n$ qubits with nearest-neighbor interactions along the three Pauli axes.

The system is initialized in the product state

\begin{equation}
    \ket{\psi_0}=\bigotimes_{j=0}^{n-1}Q_j\ket{0},
    \label{eq:initial_state}
\end{equation}

\noindent where the single-qubit unitaries $Q_j$ are determined by a fixed preparation seed and remain unchanged across input observations.

Each input coordinate $z_a$ is mapped to a bounded interval through the nonlinear transformation

\begin{equation}
    s_a=2\pi\tanh(z_a/3).
    \label{eq:scaling}
\end{equation}

On each edge $e=(j,j+1)$ of the chain, the quantum circuit applies Pauli-product rotations of the form

\begin{equation}
    R_{PP}^{e}(\theta)=
    \exp[-i\theta(P_jP_{j+1})/2],
    \quad P\in\{X,Y,Z\},
    \label{eq:rotation}
\end{equation}

\noindent where $X$, $Y$, and $Z$ are the Pauli operators.

Two encoding strategies can be employed. In the independent-axis encoding, different input coordinates determine the angles of the $XX$, $YY$, and $ZZ$ rotations on each edge, allowing an interaction block to accommodate $3(n-1)$ input coordinates. In the shared-angle encoding, a single input coordinate determines all three rotation angles on a given edge, allowing each block to accommodate $n-1$ input coordinates.

The inputs are distributed over $B$ interaction blocks, and the rotation angle associated with input $z_a$ is given by

\begin{equation}
    \theta_a=\frac{\alpha s_a}{2B}
    =\frac{\alpha\pi}{B}\tanh(z_a/3),
    \label{eq:encoding_angle}
\end{equation}

\noindent where $\alpha$ controls the interaction strength. Unassigned rotation angles are set to zero.

\begin{figure}[t]
 \centering
 \includegraphics[width=0.72\linewidth]{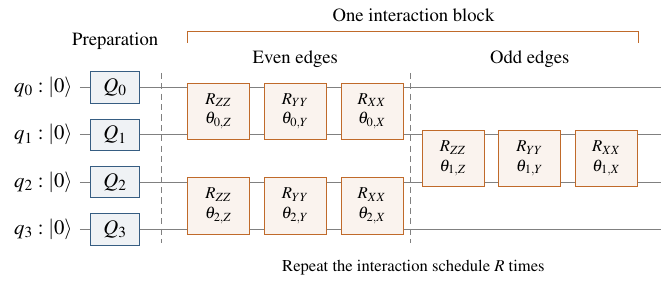}
 \caption{
 One block of the Heisenberg circuit for $n=4$, adapted from do Carmo \emph{et al.}~\cite{pqfm}. The rotations on the two outer edges precede those on the middle edge. The angle $\theta_{j,P}$ corresponds to the generator $P_jP_{j+1}$.}
 \label{fig:heisenberg_circuit}
\end{figure}

Within each interaction block, rotations are first applied to the disjoint pairs $(q_0,q_1),\allowbreak(q_2,q_3),\ldots$, followed by the pairs $(q_1,q_2),\allowbreak(q_3,q_4),\ldots$, as illustrated in Fig.~\ref{fig:heisenberg_circuit}. The sequence of $B$ interaction blocks is repeated $R$ times without reinitializing the quantum state.

Following the quantum evolution, the expectation values of the three single-qubit Pauli operators are evaluated at each site,

\begin{equation}
    \phi_{j,P}(z)=
    \bra{\psi(z)}P_j\ket{\psi(z)},
    \quad P\in\{X,Y,Z\}.
    \label{eq:local_observables}
\end{equation}

The resulting Heisenberg PQFM therefore generates $m=3n$ quantum features for each input observation.
\subsection{Scalable Computational Architecture}
\label{sec:simulation}

The classical simulation of quantum circuits represents a computational bottleneck when applying PQFMs to datasets containing thousands of observations. In conventional state-vector simulation, an $n$-qubit quantum state requires $2^n$ complex amplitudes, resulting in exponential memory requirements with respect to the number of qubits. In double precision, the 19-qubit state vector used for SIA-SUS occupies 8~MiB, whereas the 29-qubit state vector required for ANS would occupy 8~GiB. Both fit on the 40~GB NVIDIA A100 used for the benchmarks. However, when the feature map extracts only local expectation values, simulating the entire quantum state may be unnecessary. Since we are not trying to demonstrate a quantum advantage here, but rather to investigate the predictive utility of quantum-derived features in healthcare applications, the efficient classical simulability of the Heisenberg PQFM is consistent with the objectives of this study and provides a practical means of conducting this investigation at scale.

\subsubsection{TileLang-Based Simulation}
\label{subsec:tilelang}

To address these computational challenges, we extend \textit{pqfmlib}~\cite{carmo_pqfmlib_2026} with a backend based on TileLang~\cite{tilelang,tilelangsoftware}, a tiled programming framework for developing high-performance computational kernels on GPUs. The proposed implementation complements the existing Qiskit and CUDA-Q backends by providing specialized GPU kernels tailored to the mathematical structure and connectivity of the Heisenberg PQFM, rather than relying exclusively on general-purpose quantum circuit simulation.

Our approach combines four complementary optimizations: (i) restricting quantum evolution to the causal cones of local observables; (ii) exploiting algebraic identities of Heisenberg interactions to fuse Pauli-product rotations into single operations, reducing redundant accesses to the state vector; (iii) sharing local quantum evolutions among multiple observables and computing their expectation values directly from the resulting amplitudes; and (iv) employing batched GPU execution to exploit parallelism across independent observations, local quantum evolutions, and state-vector amplitudes. Together, these optimizations reduce the computational workload and memory-access overhead associated with quantum feature extraction. All expectation values are evaluated using double-precision arithmetic without statistical sampling or approximations to the underlying quantum circuit.

\subsubsection{Causal Cone Reduction}
\label{subsec:causal_cone}

Although the Heisenberg PQFM encodes classical data into an $n$-qubit quantum state, its output consists exclusively of single-qubit Pauli expectation values. For a local observable $O_k$, the corresponding expectation value can be expressed in the Heisenberg picture as

\begin{equation}
    \langle O_k\rangle=
    \bra{\psi_0}U^{\dagger}(z)O_kU(z)\ket{\psi_0}.
    \label{eq:heisenberg_picture}
\end{equation}

Quantum gates acting outside the support of the backward-evolved observable cancel with their adjoints and do not contribute to its expectation value. Consequently, only the gates and qubits within the backward causal cone of $O_k$ need to be simulated.

Consider, for example, a circuit with two repetitions ($R=2$) of a single interaction block ($B=1$), and a local Pauli observable acting on qubit $q_8$. Tracing the observable backward through the four interaction layers produces the following successive supports:

\begin{equation}
    \{8\}\rightarrow[7,8]\rightarrow[6,9]
    \rightarrow[5,10]\rightarrow[4,11].
    \label{eq:causal_cone}
\end{equation}

\begin{figure}[!t]
    \centering
    \includegraphics[width=0.66\linewidth]{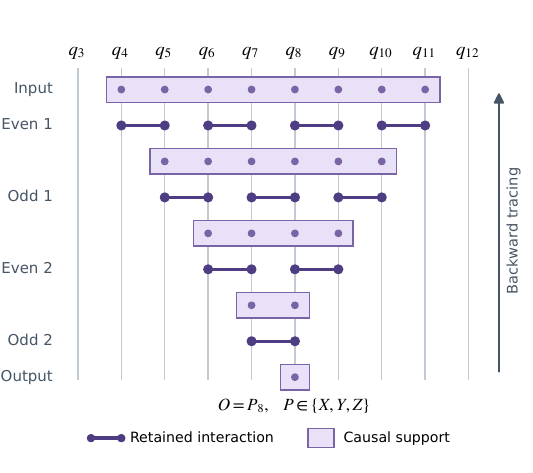}
    \caption{Backward causal cone of a local Pauli observable acting on qubit $q_8$ for $B=1$ and $R=2$. The shaded regions indicate the structural support of the backward-evolved observable, while the highlighted interactions represent the gates retained in the reduced simulation.}
    \label{fig:causal_cone}
\end{figure}

As illustrated in Fig.~\ref{fig:causal_cone}, the backward causal cone expands through the four interaction layers, reaching a maximum of eight qubits. Thus, evaluating a local observable at $q_8$ requires simulating only eight qubits and ten nearest-neighbor interactions, independently of the total chain length, provided that the observable is sufficiently far from the chain boundaries.

Since the initial quantum state is a product state, the reduced simulation can be initialized directly as

\begin{equation}
    \ket{\psi_0^{\mathrm{local}}}
    =\bigotimes_{j=4}^{11}Q_j\ket{0}.
    \label{eq:local_initial_state}
\end{equation}

The retained interactions are subsequently applied in their original temporal order. This procedure requires only $2^8=256$ complex amplitudes and yields the same local expectation values as the full state-vector simulation, up to numerical precision.

More generally, the growth of causal cones in geometrically local quantum circuits is bounded by the circuit depth and the dimensionality of the interaction topology~\cite{bravyi2021classical,okada2023classically}. For the one-dimensional even--odd interaction pattern considered here, each interaction block consists of two layers of nearest-neighbor interactions. Consequently, a sequence of $B$ blocks repeated $R$ times comprises $L=2BR$ interaction layers.

Starting from a single-qubit observable, the first backward propagation step can expand its support to at most two qubits. Each subsequent layer can enlarge the support by at most one qubit at each boundary of the corresponding interval. Therefore, after $L\geq 1$ layers, the number of qubits within the causal cone satisfies

\begin{equation}
    w_L \leq \min\{n,2+2(L-1)\}
    = \min\{n,4BR\},
    \label{eq:cone_width}
\end{equation}

where $n$ is the total number of qubits of the circuit. For the benchmark configuration ($B=1$ and $R=2$), this bound limits the backward causal cone of any single-qubit observable to eight qubits, as illustrated in Fig.~\ref{fig:causal_cone}. Since the initial state is a product state, the memory required to simulate an individual causal cone scales as $O(2^{\min(n,4BR)})$. For fixed $B$ and $R$, this requirement becomes independent of the total chain length in sufficiently large systems.

\subsubsection{Algebraic Gate Fusion}
\label{subsec:algebraic_simplification}

In addition to reducing the number of simulated qubits through causal cones, we exploit gate fusion, a well-established optimization in classical quantum circuit simulation~\cite{smelyanskiy2016qhipster,haner201745qubit}. This technique combines multiple quantum gates into a single operation, reducing redundant accesses to the state-vector amplitudes.

For the Heisenberg PQFM, we exploit the algebraic structure of the nearest-neighbor interactions to construct a specialized fused operator. The three Pauli-product generators acting on the same edge commute,

\begin{equation}
\begin{split}
    [X\otimes X,Y\otimes Y]&=0,\\
    [Y\otimes Y,Z\otimes Z]&=0,\\
    [Z\otimes Z,X\otimes X]&=0.
\end{split}
\end{equation}

Consequently, the three rotations can be combined exactly into a single two-qubit operator,

\begin{equation}
    U_e(a,b,c)=
    \exp\left[-\frac{i}{2}H_e(a,b,c)\right],
    \label{eq:fused_interaction}
\end{equation}

\noindent where

\begin{equation}
    H_e(a,b,c)=
    aX\otimes X+bY\otimes Y+cZ\otimes Z,
    \label{eq:edge_generator}
\end{equation}

\noindent and $a$, $b$, and $c$ are the rotation angles associated with the $XX$, $YY$, and $ZZ$ interactions, respectively.

Each generator preserves the parity of the two computational basis bits. Thus, in the ordered basis $(\ket{00},\ket{11},\ket{01},\ket{10})$, the interaction generator becomes

\begin{equation}
    H_e=
    \begin{pmatrix}
        cI+(a-b)X & 0\\
        0 & -cI+(a+b)X
    \end{pmatrix}.
\end{equation}

Using the identity $e^{-i\beta X}=\cos(\beta)I-i\sin(\beta)X$, the corresponding unitary operator can be expressed in terms of two independent parity blocks,

\begin{align}
    U_{\mathrm{even}} &=
    e^{-ic/2}
    \left[
        \cos\frac{a-b}{2}I
        -i\sin\frac{a-b}{2}X
    \right],\\
    U_{\mathrm{odd}} &=
    e^{ic/2}
    \left[
        \cos\frac{a+b}{2}I
        -i\sin\frac{a+b}{2}X
    \right].
    \label{eq:parityblocks}
\end{align}

Here, $X$ exchanges the two amplitudes within each parity subspace. This decomposition allows the three Pauli-product rotations to be evaluated in a single pass over the state vector, without constructing a generic dense two-qubit matrix.


For the shared-angle encoding ($a=b=c=\theta$), the even-parity block reduces to $e^{-i\theta/2}I$. This phase must be retained relative to the odd-parity block. A further simplification can be obtained using the SWAP operator $S$. Since $X\otimes X+Y\otimes Y+Z\otimes Z=2S-I$ and $S^2=I$, the fused interaction becomes
\begin{equation}
U_e(\theta)=e^{i\theta/2}\left(\cos\theta\,I-i\sin\theta\,S\right).
\label{eq:exchange}
\end{equation}
The global phase $e^{i\theta/2}$ does not affect the expectation values. Consequently, each amplitude can be updated using only its original value and the amplitude associated with the computational basis index obtained by exchanging the two interacting qubits. Although the generators commute within the same edge, the original ordering of interactions on overlapping edges is preserved.

For a causal cone containing $w$ qubits, each fused interaction can be evaluated over $2^{w-2}$ independent groups of four amplitudes. In the eight-qubit causal cone illustrated in Fig.~\ref{fig:causal_cone}, this corresponds to 64 groups. Applying the fused operator reduces the number of state-vector passes required for the ten retained interactions from 30 to 10, relative to a gate-by-gate implementation, without introducing approximations to the quantum evolution.

\subsubsection{One Evolution for Two Sites in ANS}
\label{subsec:batched_execution}

Although causal-cone reduction substantially decreases the number of simulated qubits, independently evolving the cone associated with each local observable may introduce redundant computations. In the even--odd circuit architecture considered in this work, qubits connected by an interaction in the final layer share the same backward structural causal cone. Their local Pauli expectation values can therefore be extracted from a single reduced quantum evolution.

Consider qubits $q_7$ and $q_8$ for $B=1$ and $R=2$. Their final interaction is with each other, and tracing either site backward through the circuit yields the same eight-qubit causal cone. A single reduced evolution therefore provides six expectation values, corresponding to the three local Pauli operators at each site.

For a chain of $n$ qubits, the number of local evolutions required by this grouping strategy is

\begin{equation}
    N_{\mathrm{evol}}=
    \left\lfloor\frac{n-1}{2}\right\rfloor+
    1+(n-1)\bmod 2
    =
    \left\lfloor\frac{n}{2}\right\rfloor+1,
    \label{eq:local_evolutions}
\end{equation}

\noindent considering an odd-edge final interaction layer. For the 29-qubit ANS configuration, 15 local evolutions are sufficient to extract all 87 single-qubit Pauli expectation values.

The expectation values are computed directly from the resulting state-vector amplitudes. Let $u$ and $v$ denote pairs of amplitudes whose computational basis indices differ only at the target qubit, corresponding to its states $\ket{0}$ and $\ket{1}$, respectively. The local Pauli expectation values are given by

\begin{align}
    \langle X\rangle &=
    \sum_{(u,v)}2\operatorname{Re}(u^*v),\\
    \langle Y\rangle &=
    \sum_{(u,v)}2\operatorname{Im}(u^*v),\\
    \langle Z\rangle &=
    \sum_{(u,v)}(|u|^2-|v|^2).
    \label{eq:pauli_readout}
\end{align}

The TileLang implementation further exploits the independence of input observations and local evolutions through batched GPU execution. In the eight-qubit shared-angle implementation, each local evolution is assigned to a CUDA thread block containing 256 threads, with each thread responsible for updating one complex amplitude. Boundary cones are padded with identities to retain a uniform computational structure.

Two 4~KiB buffers in shared memory are used alternately to store the input and output amplitudes of successive interactions. This organization ensures that each amplitude update uses the state associated with the preceding interaction.

With 1,024 observations per batch, the ANS implementation generates $15\times1,024=15,360$ independent CUDA thread blocks, enabling parallel execution across observations, causal cones, and state-vector amplitudes.

\subsection{Feature Extraction Time}
\label{sec:timing}
Using local circuits, TileLang extracted all features for ten inputs in 3.4~ms on SIA-SUS and 4.3--4.4~ms on ANS (Table~\ref{tab:matchedcircuits}). Across the two tasks, TileLang was $14.6$--$16.7\times$ faster than Qiskit Aer and $35.8$--$39.1\times$ faster than CUDA-Q.

Only TileLang ran faster when we split the 19-qubit SIA-SUS chain into three circuits. Its time per batch fell by about 69\%, while Aer and CUDA-Q took 3.8\% and 45.3\% longer, respectively.

\begin{figure}[t]
    \centering
    \includegraphics[width=\textwidth]{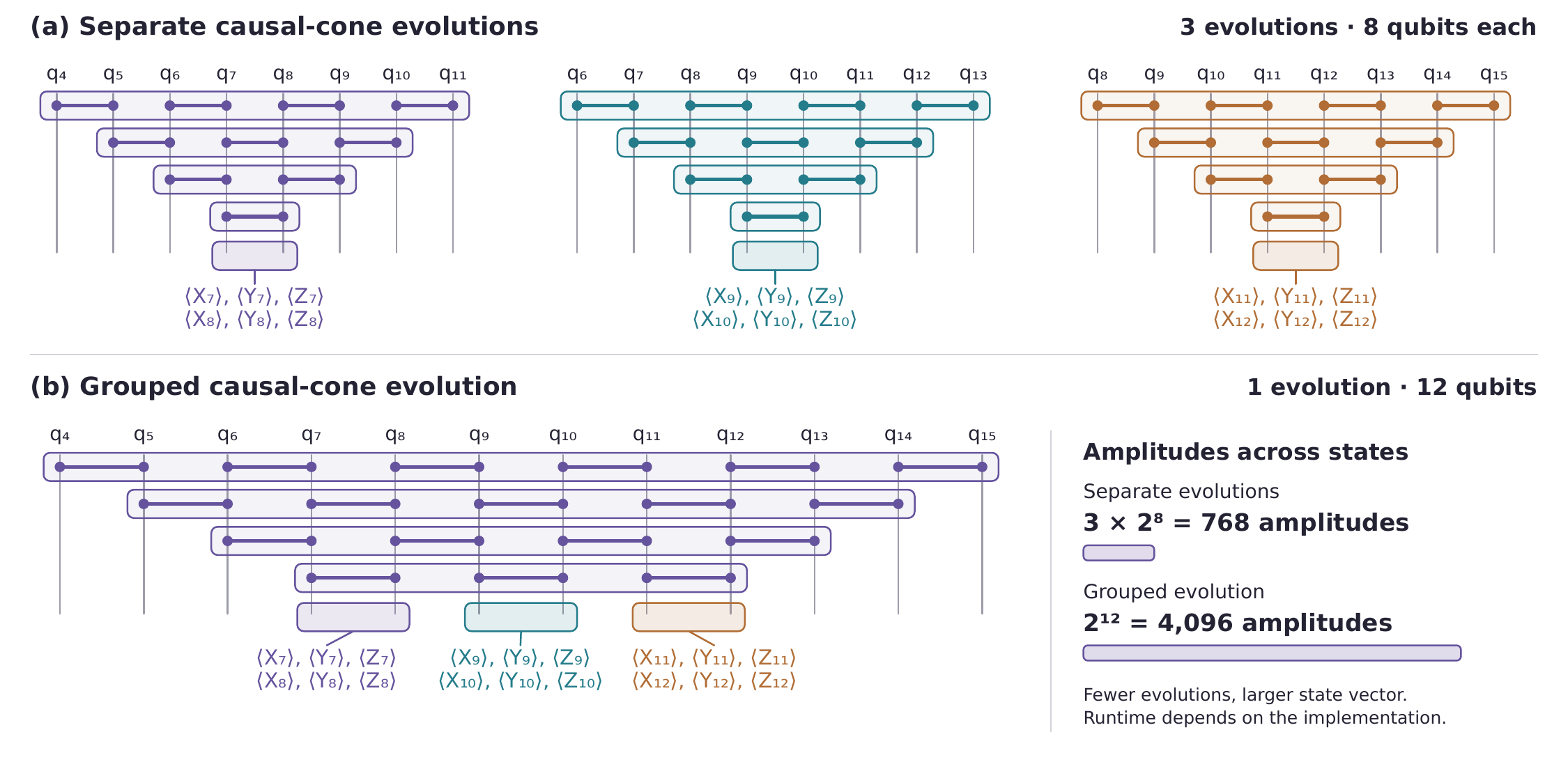}
    \caption{Overlapping causal cones on the SIA-SUS chain ($R=2$). For sites $q_7$--$q_{12}$, (a) three eight-qubit circuits and (b) one 12-qubit circuit give the same 18 Pauli expectation values.}
    \label{fig:grouped_causal_cones}
\end{figure}

\begin{table}[!t]
\centering
\caption{Median extraction time (ms) for ten inputs on a Colab A100 (40~GB, FP64). Change is relative to the full chain. Speedup is the ratio of Aer or CUDA-Q time to TileLang time.}
\label{tab:matchedcircuits}

\footnotesize
\setlength{\tabcolsep}{1.5pt}
\renewcommand{\arraystretch}{1.20}
\begin{adjustbox}{max width=\linewidth}
\begin{tabular*}{\columnwidth}{@{\extracolsep{\fill}}lrrrr@{}}
\toprule
& \multicolumn{3}{c}{\textbf{SIA-SUS} (19 qubits)} & \multicolumn{1}{c}{\textbf{ANS} (29 qubits)}\\
\cmidrule(lr){2-4}\cmidrule(l){5-5}
Simulator & Full chain & 3 circuits & Change & 4 circuits\\
\midrule
Qiskit Aer & 47.20 & 48.98 & $ +3.8\%$ & 71.79\\
TileLang & 10.87 & 3.36 & $ -69.1\%$ & 4.30\\
\textit{Speedup} & $\mathbf{4.34}\times$ & $\mathbf{14.60}\times$ & & $\mathbf{16.69}\times$\\
\midrule
CUDA-Q & 83.15 & 120.83 & $ +45.3\%$ & 172.21\\
TileLang & 10.77 & 3.38 & $ -68.6\%$ & 4.40\\
\textit{Speedup} & $\mathbf{7.72}\times$ & $\mathbf{35.77}\times$ & & $\mathbf{39.12}\times$\\
\bottomrule
\end{tabular*}
\end{adjustbox}
\end{table}

\emph{Circuits.} Figure~\ref{fig:grouped_causal_cones} illustrates the construction for six sites. Starting at $q_0$, we combined neighboring sites until adding the next would require more than 12 qubits. This gave three circuits for SIA-SUS (12, 12 and 7 qubits) and four for ANS (12, 12, 12 and 11). We timed all 57 SIA-SUS and 87 ANS expectation values per input ($R=2$, $\alpha=0.1$).

\emph{Timing.} We used ten fixed PCA inputs per task, one per test semester. In the ANS timing runs, the last seven scores were zero for the first semester and the last six for the other nine. We used all 28 scores for classification. We timed each batch from angle calculation until the results reached the CPU, excluding construction and compilation. TileLang processed all ten inputs together, Aer used runtime parameter binding and CUDA-Q ran each circuit once per input.

We ran separate comparisons against Qiskit Aer 0.18.4 and CUDA-Q 0.16.0, each with its own TileLang baseline. After two warm-up pairs we alternated the order over ten pairs of runs. We calculated changes and speedups from unrounded medians. The maximum absolute deviation from NumPy was $3.11\times10^{-15}$.

\subsection{Local Readout over Ten Semesters in ANS}

For classification on ANS, we evolved 15 local states per observation on the 29-qubit chain at $R=2$. We used the four larger subchains in Table~\ref{tab:matchedcircuits} only to compare simulators.

Refitting PCA can change the exchange angles even for observations already in the training set. We therefore computed two matrices of expectations per semester, one for model selection and one for the final fit. The latter coincides with the matrix for model selection in the next semester. Thus, 11 of the 20 matrices were distinct. All five classifiers shared each matrix.

Summed over the ten semesters, the training and validation matrices contained 65,215 rows and the refit and test matrices contained 73,686. We thus evaluated the map 138,901 times on 11,128 distinct insurer--semesters. The 15 evolutions per row give 2,083,515 local evolutions in all. TileLang returned $138{,}901\times87=12{,}084{,}387$ expectations in 146 batches of at most 1,024 rows.

We recomputed all 12,084,387 ANS expectations in NumPy, applying each gate separately in the even and odd parity sectors of the two spins. The maximum absolute difference from TileLang did not exceed $2.00\times10^{-15}$.

\section{Temporal Evaluation}
\label{sec:methods}
\subsection{Training and Test Periods}

We assigned each observation to the semester of its outcome. Although both datasets follow a semester-based temporal evaluation protocol, their prediction horizons differ. For SIA-SUS, predictions are made monthly using historical establishment-level predictors, including the 90th percentile of chemotherapy authorization counts over the preceding twelve months. The first test semester comprises predictions from January through June 2021. For example, the historical threshold for predicting January 2021 is calculated from January through December 2020, whereas the threshold for February 2021 is calculated from February 2020 through January 2021. The historical predictors are updated monthly, while the fitted classifier remains unchanged throughout the test semester. For ANS, predictions are made once per insurer per semester, using the second half of 2020 as the most recent observation period for predicting the first half of 2021.

The first fit used outcomes through June 2020. We reserved July--December 2020 for two decisions. For each classifier and feature representation, we selected the hyperparameter configuration with the highest validation average precision (AP). Among the validation scores from the selected model, we then chose the classification threshold that maximized $F_1$. We subsequently added the validation semester to the training set, refitted the classifier, and applied the same classification threshold to the test scores. The training period expanded by six months at each step. The last test period ended in December 2025 (Table~\ref{tab:counts}).

\subsection{Preprocessing and Circuit Parameters}

We imputed missing numerical values with the training medians and standardized each numerical variable. After imputation and one-hot encoding of the categorical variables, we kept the indicators binary in SIA-SUS and standardized them in ANS. For both datasets, principal component scores are used as inputs to the Heisenberg PQFM. This choice is particularly relevant for SIA-SUS, whose preprocessed representation contains 27 binary indicators among its 50 features. PCA provides an alternative representation by combining multiple predictors before encoding them into the rotation angles. All principal components are retained without whitening, preserving the dimensionality of the preprocessed representation. On adding the validation semester to the training set, we estimated all transformations anew.

\begin{table}[t]
\centering
\caption{Heisenberg maps used for classification. Both circuits use a two interaction block, with $\alpha=0.1$ and preparation seed 42. Four of the 54 angles in SIA-SUS are zero.}
\label{tab:classmaps}
\footnotesize
\setlength{\tabcolsep}{4pt}
\begin{adjustbox}{max width=\linewidth}
\begin{tabular}{@{}lcc@{}}
\toprule
 & SIA-SUS & ANS \\
\midrule
Encoding input & PCA scores & PCA scores \\
Interaction repetitions $R$ & 2 & 2 \\
Preprocessed columns $N$ & 50 & 28 \\
Qubits & 19 & 29 \\
Bonds & 18 & 28 \\
Inputs per bond & One per axis & One shared \\
Rotations per block & 54 & 84 \\
Pauli expectations & 57 & 87 \\
Predictors per fit after selection & 50 & 28 \\
\bottomrule
\end{tabular}
\end{adjustbox}
\end{table}




For SIA-SUS, we assign successive principal component scores to the $XX$, $YY$, and $ZZ$ rotations in the order in which the circuit visits the bonds. Four of the 54 angles remain zero, one on $(q_{15},q_{16})$ and all three on $(q_{17},q_{18})$. The only interaction involving $q_{18}$ thus reduces to the identity. The last spin remains in $Q_{18}\ket{0}$ through both repetitions. We include its three input-independent expectations among the 57 candidates.

For ANS, we employ the shared-angle encoding, assigning each of the 28 principal component scores to one of the 28 bonds of the 29-qubit chain. Each score determines a common rotation angle for the $XX$, $YY$, and $ZZ$ interactions on the corresponding bond, resulting in 87 local Pauli expectation values.

For both circuits, we applied the interaction block twice ($R=2$) and adopted a rotation scaling factor of $\alpha=0.1$, following the parameter configuration investigated by Ciceri \emph{et al.}~\cite{ciceri2025enhanced}. We used seed $42+j$ for the initial state preparation $Q_j$ at site $j$.

For both datasets, the classical feature engineering control was constructed by concatenating all principal component scores with the preprocessed classical predictors, whereas the hybrid representation was constructed by concatenating the Heisenberg PQFM features with the same predictors. SHAP-based feature selection was applied to both augmented representations to preserve the original number of predictors ($N=50$ for SIA-SUS and $N=28$ for ANS).

\subsection{Feature Selection and Model Fitting}

To ensure a consistent comparison across feature representations, we provide each classifier with the same number of predictors, $N$, corresponding to the dimensionality of the original preprocessed representation. For each augmented representation, we fit the classifier on all candidate features and compute the SHAP value $v_{ik}$ of feature $k$ for validation observation $i$~\cite{shap}. Given a validation set $V$, features are ranked according to their mean absolute SHAP values,
\begin{equation}
I_k=\frac{1}{|V|}\sum_{i\in V}|v_{ik}|.
\label{eq:shap}
\end{equation}

For both datasets, feature ranking was performed once per classifier, augmented representation, and temporal fold, using the first hyperparameter configuration in the grid. The $N$ highest-ranked features (50 for SIA-SUS and 28 for ANS) were subsequently used across all hyperparameter configurations. The configuration achieving the highest validation AP was selected for the final model fitting. When refitting PCA, we retained the selected principal component indices and identified each selected quantum feature by its corresponding qubit and Pauli operator.

\subsection{Classifier Hyperparameters}

We evaluated five classical machine learning classifiers: random forest (RF)~\cite{breiman2001}, XGBoost~\cite{xgboost}, histogram gradient boosting (HistGB), logistic regression (LR), and linear support vector machine (SVM)~\cite{pedregosa2011}. Table~\ref{tab:hyperparameters} summarizes the hyperparameter configurations considered for both healthcare datasets. Within each dataset, the same hyperparameter grid was employed across all three feature representations to ensure a consistent comparison. The optimal configuration was selected according to the validation average precision (AP).

\begin{table}[!t]
\centering
\caption{Classifier hyperparameters and search grids for SIA-SUS and ANS. Sets indicate the candidate values evaluated during hyperparameter optimization, whereas individual values denote fixed configurations.}
\label{tab:hyperparameters}
\small
\setlength{\tabcolsep}{8pt}
\begin{adjustbox}{max width=\linewidth}
\begin{tabular}{@{}llll@{}}
\toprule
Classifier & Hyperparameter & SIA-SUS & ANS \\
\midrule
Random Forest & Number of trees & 300 & 300 \\
 & Maximum depth & 10 & Unrestricted \\
 & Minimum samples per leaf & $\{2,5,10\}$ & $\{2,5,10\}$ \\
 & Maximum features & \{14, None\} & $\{\sqrt{N},0.3N\}$ \\
\midrule
XGBoost & Number of trees & 300 & 300 \\
 & Learning rate & $\{0.05,0.1,0.2\}$ & $\{0.05,0.1,0.2\}$ \\
 & Maximum depth & $\{4,6,8\}$ & $\{4,6,8\}$ \\
 & Minimum child weight & $\{5,10,20\}$ & $\{5,10,20\}$ \\
 & Row subsampling & 0.85 & 0.85 \\
 & Column subsampling & 0.85 & 0.85 \\
 & Tree method & Histogram & Histogram \\
\midrule
HistGB & Maximum iterations & 300 & 300 \\
 & Learning rate & $\{0.03,0.1\}$ & $\{0.03,0.05,0.1\}$ \\
 & Maximum leaf nodes & $\{7,15,31\}$ & $\{7,15,31\}$ \\
 & Minimum samples per leaf & 20 & $\{20,50\}$ \\
\midrule
Logistic Regression & Regularization parameter ($C$) & $\{0.003,0.01,0.03,0.1,0.3,1\}$ & $\{0.003,0.01,0.03,0.1,0.3,1\}$ \\
\midrule
Linear SVM & Regularization parameter ($C$) & \shortstack[l]{$\{0.0001,0.0003,0.001,$\\$0.003,0.01,0.1\}$} & \shortstack[l]{$\{0.0001,0.0003,0.001,$\\$0.003,0.01,0.1\}$} \\
\bottomrule
\end{tabular}
\end{adjustbox}
\end{table}

To account for class imbalance, random forest, logistic regression, and linear SVM employed class weights inversely proportional to the class frequencies. For the linear SVM, the decision function was used to rank the observations when computing AP.

\subsection{Average Precision}

Let $p_j$ and $r_j$ be precision and recall at the $j$th distinct score, in decreasing order. For each test semester we computed~\cite{saito2015,davis2006}
\begin{equation}
 \mathrm{AP}=\sum_j (r_j-r_{j-1})p_j,\qquad r_0=0.
 \label{eq:ap}
\end{equation}
Table~\ref{tab:xgbtest} also gives the trapezoidal area under the precision--recall curve, the area under the ROC curve and six measures at the cutoff chosen on the validation set.

We gave each semester equal weight. For each classifier we subtracted the AP of each control from the hybrid AP within the same semester. We report the mean and median of these differences in percentage points and count the semesters in which the difference was positive. Successive training periods overlap, so we use these summaries descriptively.

\section{Classification Results}
\label{sec:results}

\subsection{Chemotherapy Authorizations}

Among the 18,421 establishment--month observations included in the ten test semesters, 6,993 exhibited chemotherapy authorization counts exceeding their respective historical thresholds. Figure~\ref{fig:sia-validation-semesters} presents the average precision obtained by the five classifiers under the three investigated feature representations, while Table~\ref{tab:siapairs} summarizes the mean AP and semester-wise performance differences between the hybrid approach and its two classical counterparts.

The inclusion of Heisenberg PQFM features improved mean AP relative to conventional classical machine learning for four of the five classifiers. The largest improvement was observed for random forest, whose mean AP increased from 0.5775 to 0.6335, corresponding to a gain of 5.60 percentage points. The hybrid random forest outperformed its conventional counterpart in all ten test semesters. Smaller improvements were observed for XGBoost, histogram gradient boosting, and logistic regression, whereas linear SVM exhibited a slight decrease in mean AP.

Despite these improvements over conventional classical models, PCA-based feature engineering yielded higher mean AP than the Heisenberg PQFM for four of the five classifiers. For random forest, the PCA-based approach achieved a mean AP of 0.6587, outperforming the hybrid model in eight of the ten test semesters. For XGBoost, the PCA-based approach outperformed the hybrid model in every test semester.

Logistic regression was the only classifier for which the Heisenberg PQFM achieved higher mean AP than PCA-based feature engineering. However, the improvement was marginal ($+0.14$ percentage points), while the median paired difference favored the PCA-based approach ($-0.28$ percentage points). Each approach achieved higher AP in five of the ten test semesters.

Overall, although quantum feature engineering improved predictive performance relative to conventional classical models in most cases, these improvements were generally surpassed by a simple classical feature engineering strategy based on PCA.


\begin{figure}[t]
\centering
\def\xfigwd{\columnwidth}%
\begin{adjustbox}{max width=\linewidth}
\input{figures/sia19_pca_final}%
\end{adjustbox}
\caption{SIA-SUS chemotherapy authorization prediction. Average precision across ten consecutive test semesters for conventional classical machine learning, PCA-based feature engineering, and Heisenberg PQFM-based feature engineering. The Heisenberg PQFM employs PCA-based encoding on a 19-qubit chain with $R=2$, $\alpha=0.1$, and preparation seed 42. H1 and H2 denote the two halves of the year, respectively. Boldface indicates the highest mean AP for each classifier.}
\label{fig:sia-validation-semesters}
\end{figure}

\begin{table}[t]
\centering
\caption{SIA-SUS classification results. Mean AP of the Heisenberg PQFM-enhanced models and paired AP differences relative to the conventional classical and PCA-based approaches, expressed in percentage points. Positive differences favor the hybrid model. Wins denote the number of test semesters in which the hybrid model achieved higher AP.}
\label{tab:siapairs}
\footnotesize
\setlength{\tabcolsep}{2pt}
\begin{adjustbox}{max width=\linewidth}
\begin{tabular}{@{}lrrrrrrr@{}}
\toprule
& Hybrid & \multicolumn{3}{c}{Against classical} & \multicolumn{3}{c}{Against PCA} \\
\cmidrule(lr){3-5}\cmidrule(l){6-8}
Classifier & AP & Mean & Med. & Wins & Mean & Med. & Wins \\
\midrule
Random forest & 0.6335 & $+5.60$ & $+5.49$ & 10 & $-2.53$ & $-2.66$ & 2 \\
XGBoost & 0.6491 & $+0.77$ & $+0.53$ & 7 & $-2.53$ & $-2.56$ & 0 \\
Hist. boosting & 0.6426 & $+1.21$ & $+1.27$ & 9 & $-3.17$ & $-3.20$ & 1 \\
Logistic reg. & 0.5947 & $+0.47$ & $+0.55$ & 6 & $+0.14$ & $-0.28$ & 5 \\
Linear SVM & 0.5743 & $-0.11$ & $-0.88$ & 3 & $-0.54$ & $-0.94$ & 3 \\
\bottomrule
\end{tabular}
\end{adjustbox}
\end{table}

\subsection{Claim Denials}

Among the 8,471 insurer--semester observations included in the ten test semesters, 754 exhibited a final claim denial rate of at least 10\%. Figure~\ref{fig:ans-denials-r2} presents the average precision obtained by the five classifiers under the three investigated feature representations, while Table~\ref{tab:anspairs} summarizes the mean AP and semester-wise performance differences between the hybrid approach and its two classical counterparts.

In contrast to the results obtained for SIA-SUS, the inclusion of Heisenberg PQFM features did not improve mean AP relative to conventional classical machine learning for four of the five classifiers. Similarly, PCA-based feature engineering did not outperform the conventional classical models for these four classifiers. Random forest achieved the highest mean AP among the investigated classifiers, reaching 0.7096 with the original preprocessed variables, compared with 0.7070 for the PCA-based approach and 0.6864 for the Heisenberg PQFM-enhanced model.

The two gradient boosting classifiers had lower mean AP than their PCA counterparts. XGBoost achieved a mean AP of 0.6607 with quantum-generated features, compared with 0.6704 for PCA-based features, corresponding to a decrease of 0.97 percentage points. The hybrid XGBoost model outperformed the PCA-based model in four of the ten test semesters. Histogram gradient boosting exhibited a decrease of 0.20 percentage points, outperforming the PCA-based approach in four test semesters. However, neither hybrid model surpassed its conventional classical counterpart in terms of mean AP.

Overall, the ANS results indicate that neither classical nor quantum feature engineering provided a consistent predictive benefit over the original preprocessed representation. Only for the linear SVM did the Heisenberg PQFM yield higher mean AP than both the PCA-based approach and conventional classical machine learning (0.6374 versus 0.6362 and 0.6335, respectively).

\begin{table}[t]
\centering
\caption{ANS classification results. Mean AP of the Heisenberg PQFM-enhanced models and paired AP differences relative to the conventional classical and PCA-based approaches, expressed in percentage points. Positive differences favor the hybrid model. Wins denote the number of test semesters in which the hybrid model achieved higher AP.}
\label{tab:anspairs}
\footnotesize
\setlength{\tabcolsep}{2pt}
\begin{adjustbox}{max width=\linewidth}
\begin{tabular}{@{}lrrrrrrr@{}}
\toprule
& Hybrid & \multicolumn{3}{c}{Against classical} & \multicolumn{3}{c}{Against PCA} \\
\cmidrule(lr){3-5}\cmidrule(l){6-8}
Classifier & AP & Mean & Med. & Wins & Mean & Med. & Wins \\
\midrule
Random forest  & 0.6864 & $-2.32$ & $-1.97$ & 2 & $-2.06$ & $-1.95$ & 0 \\
XGBoost        & 0.6607 & $-2.21$ & $-1.97$ & 4 & $-0.97$ & $-1.01$ & 4 \\
Hist. boosting & 0.6703 & $-1.00$ & $-0.10$ & 5 & $-0.20$ & $-0.97$ & 4 \\
Logistic reg.  & 0.6522 & $-0.36$ & $+0.09$ & 6 & $-0.20$ & $+0.01$ & 5 \\
Linear SVM     & 0.6374 & $+0.39$ & $+0.29$ & 7 & $+0.12$ & $-0.04$ & 5 \\
\bottomrule
\end{tabular}
\end{adjustbox}
\end{table}

\subsection{Classification Performance at Validation-Selected Thresholds}

While AP evaluates predictive performance independently of a specific classification threshold, practical healthcare applications require binary decisions based on the classifier scores. For each temporal fold and feature representation, we selected the classification threshold that maximized the $F_1$ score on the validation set and subsequently applied it to the corresponding test predictions after model refitting.

For XGBoost, the Heisenberg PQFM-enhanced model yielded 58 fewer true positives and 214 fewer false positives than the conventional classical model on SIA-SUS. On ANS, the hybrid model yielded 37 more true positives and 80 more false positives. These counts were aggregated across the ten test semesters.

These results illustrate the trade-off between identifying positive cases and generating false alerts at the selected operating thresholds. Table~\ref{tab:xgbtest} reports the corresponding classification metrics averaged across the ten test semesters.

\begin{figure}[t]
\centering
\def\scoreFile{sections/ans29-r2-clean.csv}%
\begin{adjustbox}{max width=\linewidth}
\input{figures/ans29.tex}%
\end{adjustbox}
\caption{ANS claim denials. Average precision by test semester for the 29-qubit chain with two repetitions of one exchange block ($R=2$). H1 and H2 denote the two halves of the year. Boldface marks the highest mean AP for each classifier.}
\label{fig:ans-denials-r2}
\end{figure}

\section{Discussion and Limitations}
\label{sec:discussion}

The experimental results highlight the importance of evaluating quantum feature maps against classical feature engineering strategies rather than exclusively against conventional machine learning models. For SIA-SUS, the Heisenberg PQFM improved mean AP for four of the five classifiers relative to the conventional classical approach. However, PCA-based feature engineering outperformed the quantum-enhanced approach for four classifiers. For ANS, only the linear SVM achieved higher mean AP with the Heisenberg PQFM than with both classical approaches. These findings indicate that improvements obtained by augmenting classical representations with quantum-generated features do not necessarily constitute evidence of a predictive benefit specific to quantum feature engineering, reinforcing the importance of appropriate classical controls in QML benchmarking~\cite{bowles2024}.



The expressivity of the Heisenberg PQFM may also depend on the interaction strength $\alpha$, which controls the rotation angles. For sufficiently small angles, a rotation generated by an operator $G$ admits the first-order approximation
\begin{equation}
U(\theta)=e^{-i\theta G/2}=I-\frac{i\theta}{2}G+O(\theta^2),
\label{eq:smallangle}
\end{equation}
where $G$ corresponds to an individual Pauli-product operator in the independent-axis encoding or to the sum of the three Pauli-product operators in the shared-angle encoding. In this regime, the resulting expectation values are approximately linear combinations of the transformed input coordinates, whereas higher-order terms introduce more complex interactions between them. Exploratory experiments with different values of $\alpha$ did not reveal substantial changes in predictive performance within the investigated parameter range. This suggests that the observed results cannot be attributed solely to the interaction strength adopted in the main experiments, although a more comprehensive investigation of circuit expressivity remains necessary.


Although the expanding-window evaluation protocol preserves the chronological ordering of observations, the experiments were conducted retrospectively using administrative healthcare datasets. For SIA-SUS, the processing month does not necessarily establish when the corresponding records became available for operational decision-making~\cite{leakage}. For ANS, subsequent revisions may also modify previously reported denial rates. Among 827 insurer records matched across two data releases for the first half of 2025, eleven changed classification relative to the 10\% denial threshold. Consequently, the reported results characterize retrospective predictive performance rather than prospective real-time deployment. The latter would require access to the data releases available at each prediction date.


From a computational perspective, the proposed TileLang implementation substantially reduces the cost of Heisenberg PQFM feature extraction by exploiting circuit locality, algebraic simplifications, and specialized GPU execution. Increasing the total circuit width from 19 to 29 qubits increases the size of the complete state vector by a factor of $2^{10}$. However, for the investigated configuration with $R=2$, inspired by the longer Heisenberg circuit studied by Ciceri \emph{et al.}~\cite{ciceri2025enhanced}, the maximum width of an individual causal cone remains eight qubits. The computational cost of local simulation nevertheless depends on the circuit depth and interaction topology, which determine the effective support of each observable. The grouping of neighboring observable sites also introduces a trade-off between the number of independent evolutions and the dimensions of the reduced state vectors. Therefore, the computational efficiency demonstrated in this study should not be generalized directly to deeper circuits or quantum feature maps with different connectivity structures.

Finally, all quantum features were obtained through classical simulation using expectation values evaluated up to floating-point numerical precision, without finite-shot fluctuations or quantum hardware noise. The reported computational speedups concern classical simulation backends and do not constitute evidence of quantum computational advantage. Similarly, the absence of consistent predictive improvements in the investigated experiments does not exclude the potential utility of other quantum feature maps, encoding strategies, interaction strengths, circuit architectures, or observable sets. Rather, our findings emphasize the need for rigorous benchmarking against competitive classical feature engineering methods when investigating quantum-enhanced machine learning in real-world healthcare applications.

\section{Conclusion}
\label{sec:conclusion}

In this study, we investigated the predictive utility and computational scalability of the Heisenberg PQFM in two real-world Brazilian healthcare applications comprising 46,428 distinct observations. To the best of our knowledge, this constitutes one of the largest sample-wise evaluations of Hamiltonian-based PQFMs on real-world tabular datasets \cite{simen2025digitized, simen2025quenched, ciceri2025enhanced, ferenczi2025credit}. To enable large-scale quantum feature extraction, we extended \textit{pqfmlib} with a specialized TileLang backend combining causal cone reduction, algebraic gate fusion, reuse of quantum evolutions, and batched GPU execution. On a Colab A100, TileLang extracted features for ten inputs $35.77\times$ faster than CUDA-Q on SIA-SUS and $39.12\times$ faster on ANS.

Despite these computational improvements, the Heisenberg PQFM did not demonstrate consistent predictive benefits over classical alternatives. For SIA-SUS, quantum feature engineering improved mean AP relative to conventional classical models for four of the five classifiers, but was outperformed by PCA-based feature engineering in four cases. For ANS, neither feature engineering strategy surpassed the conventional classical models in terms of mean AP for four of the five classifiers.

Although the efficient classical simulability of the investigated Heisenberg PQFM removes the need for quantum hardware in the considered setting, it does not preclude its potential utility as a quantum-inspired feature engineering method. Nevertheless, improvements over conventional classical classifiers alone are insufficient to establish the effectiveness of quantum feature extraction. Our results demonstrate the importance of including classical feature engineering methods as competitive baselines under equivalent experimental conditions. Such comparisons are essential to determine whether the predictive improvements associated with quantum feature maps exceed those achievable through conventional classical transformations.

\FloatBarrier
\appendix
\section{Supplementary Experimental Results}
\label{app:semesters}

Table~\ref{tab:counts} summarizes the training, validation, and test sample sizes for each temporal fold, including the number of positive observations. The training and validation sets correspond to the partitions used before the final model refitting. Table~\ref{tab:xgbtest} complements the main classification results by reporting additional performance metrics for XGBoost and the median AP for all five classifiers across the ten test semesters. Unlike Tables~\ref{tab:siapairs} and~\ref{tab:anspairs}, which report medians of paired AP differences, this table reports the median AP of each approach independently.

\begin{table}[!t]
\centering
\caption{Sample sizes for the ten temporal folds of SIA-SUS (establishment--months) and ANS (insurer--semesters). The numbers of positive observations are shown in parentheses. H1 and H2 denote the first and second halves of the outcome year, respectively.}
\label{tab:counts}
\footnotesize
\begin{adjustbox}{max width=\linewidth}
\begin{tabular*}{\textwidth}{@{\extracolsep{\fill}}lrrrrrr@{}}
\toprule
 & \multicolumn{3}{c}{SIA-SUS} & \multicolumn{3}{c}{ANS} \\
\cmidrule(lr){2-4}\cmidrule(l){5-7}
Test period & Training & Validation & Test & Training & Validation & Test \\
\midrule
2021 H1 & 15080 (5480) & 1799 (575) & 1812 (619) & 1773 (166) & 884 (83) & 882 (76) \\
2021 H2 & 16879 (6055) & 1812 (619) & 1810 (586) & 2657 (249) & 882 (76) & 874 (75) \\
2022 H1 & 18691 (6674) & 1810 (586) & 1816 (575) & 3539 (325) & 874 (75) & 868 (66) \\
2022 H2 & 20501 (7260) & 1816 (575) & 1824 (637) & 4413 (400) & 868 (66) & 855 (71) \\
2023 H1 & 22317 (7835) & 1824 (637) & 1844 (671) & 5281 (466) & 855 (71) & 841 (68) \\
2023 H2 & 24141 (8472) & 1844 (671) & 1847 (797) & 6136 (537) & 841 (68) & 834 (74) \\
2024 H1 & 25985 (9143) & 1847 (797) & 1855 (728) & 6977 (605) & 834 (74) & 826 (76) \\
2024 H2 & 27832 (9940) & 1855 (728) & 1850 (813) & 7811 (679) & 826 (76) & 831 (81) \\
2025 H1 & 29687 (10668) & 1850 (813) & 1870 (699) & 8637 (755) & 831 (81) & 828 (77) \\
2025 H2 & 31537 (11481) & 1870 (699) & 1893 (868) & 9468 (836) & 828 (77) & 832 (90) \\
\bottomrule
\end{tabular*}
\end{adjustbox}
\end{table}

\begin{table}[!t]
\centering
\caption{Complementary classification results for SIA-SUS and ANS. The upper section reports the mean and sample standard deviation of XGBoost performance metrics across ten test semesters, while the lower section presents the median AP for all five classifiers. Classical denotes the conventional approach, whereas PCA and Heisenberg ($R=2$ for both datasets) denote the corresponding feature engineering approaches. Threshold-dependent metrics are computed using the classification thresholds selected by maximizing the validation $F_1$ score.}
\label{tab:xgbtest}
\scriptsize
\setlength{\tabcolsep}{2pt}
\begin{adjustbox}{max width=\linewidth}
\begin{tabular*}{\textwidth}{@{\extracolsep{\fill}}lcccccc@{}}
\toprule
& \multicolumn{3}{c}{SIA-SUS} & \multicolumn{3}{c}{ANS} \\
\cmidrule(lr){2-4}\cmidrule(l){5-7}
Measure & Classical & PCA & Heisenberg & Classical & PCA & Heisenberg \\
\midrule
Average precision & $0.6414\pm0.0753$ & $0.6743\pm0.0841$ & $0.6491\pm0.0782$ & $0.6828\pm0.0471$ & $0.6704\pm0.0510$ & $0.6607\pm0.0634$ \\
PR AUC (trapezoidal) & $0.6405\pm0.0756$ & $0.6737\pm0.0844$ & $0.6485\pm0.0785$ & $0.6783\pm0.0483$ & $0.6657\pm0.0511$ & $0.6561\pm0.0650$ \\
ROC AUC & $0.7550\pm0.0316$ & $0.7769\pm0.0398$ & $0.7610\pm0.0374$ & $0.9397\pm0.0164$ & $0.9323\pm0.0196$ & $0.9326\pm0.0199$ \\
Accuracy & $0.6643\pm0.0442$ & $0.6720\pm0.0539$ & $0.6731\pm0.0286$ & $0.9360\pm0.0132$ & $0.9388\pm0.0084$ & $0.9309\pm0.0091$ \\
Precision & $0.5427\pm0.0749$ & $0.5499\pm0.0794$ & $0.5501\pm0.0580$ & $0.6517\pm0.0983$ & $0.6605\pm0.0739$ & $0.6087\pm0.0798$ \\
Recall & $0.7567\pm0.0821$ & $0.7883\pm0.0841$ & $0.7443\pm0.1184$ & $0.6610\pm0.0976$ & $0.6644\pm0.0867$ & $0.7082\pm0.1221$ \\
$F_1$ & $0.6279\pm0.0597$ & $0.6432\pm0.0635$ & $0.6274\pm0.0627$ & $0.6470\pm0.0568$ & $0.6567\pm0.0508$ & $0.6433\pm0.0340$ \\
Specificity & $0.6073\pm0.0905$ & $0.5999\pm0.1046$ & $0.6231\pm0.0917$ & $0.9631\pm0.0187$ & $0.9659\pm0.0115$ & $0.9527\pm0.0189$ \\
Balanced accuracy & $0.6820\pm0.0274$ & $0.6941\pm0.0365$ & $0.6837\pm0.0261$ & $0.8121\pm0.0437$ & $0.8151\pm0.0406$ & $0.8304\pm0.0526$ \\
\midrule
\multicolumn{7}{l}{\emph{Median average precision by classifier}} \\
Random forest & 0.5744 & 0.6682 & 0.6330 & 0.7235 & 0.7176 & 0.7083 \\
XGBoost & 0.6486 & 0.6767 & 0.6567 & 0.6763 & 0.6750 & 0.6746 \\
Histogram boosting & 0.6299 & 0.6851 & 0.6457 & 0.6802 & 0.6901 & 0.6725 \\
Logistic regression & 0.5985 & 0.6017 & 0.6077 & 0.6559 & 0.6483 & 0.6615 \\
Linear SVM & 0.5735 & 0.5821 & 0.5678 & 0.6266 & 0.6317 & 0.6332 \\
\bottomrule
\end{tabular*}
\end{adjustbox}
\end{table}

\FloatBarrier
\section*{Acknowledgment}
The authors gratefully acknowledge the financial support provided by the National Council for Scientific and Technological Development (CNPq), under grant no. 317696/2025-4, the São Paulo Research Foundation (FAPESP), under grant no. 2026/00378-3 (R. S. C.), the Brazilian Agency for Industrial Research and Innovation (EMBRAPII), and the Brazilian Micro and Small Business Support Service (SEBRAE).
\bibliographystyle{IEEEtran}
\bibliography{references}
\end{document}